\documentclass[aps,pre,twocolumn,superscriptaddress,nofootinbib]{revtex4-1}

\usepackage[utf8]{inputenc}
\usepackage[T1]{fontenc}
\usepackage{amsmath,amssymb}
\usepackage{graphicx}
\usepackage{hyperref}
\usepackage{url}
\usepackage{xcolor}

\begin{document}

\title{de Gennes--Suzuki--Kubo Mean-Field Quantum Ising Annealing for Ground-State Energy Estimates of Many-Body Systems}

\author{Soumyajyoti Biswas}
\altaffiliation{Email: soumyajyoti.b@srmap.edu.in} 
\affiliation{Department of Physics \& Quantum Technology Institute, SRM University--AP, Andhra Pradesh 522240, India}

\author{Bikas K. Chakrabarti}
\altaffiliation{Email: bikask.chakrabarti@saha.ac.in} 
\affiliation{Indian Statistical Institute, Kolkata 700108, India}
\affiliation{Saha Institute of Nuclear Physics, Kolkata 700064, India}

\begin{abstract}
    In this mini review we show how the development of Ising model in
transverse field by de Gennes, following Anderson's mapping of the BCS
Hamiltonian, with the application of  Suzuki-Kubo's mean field Ising
dynamics helped the development of mean field Ising quantum annealing
dynamics of complex many body systems. 
Although the mean field dynamics make the magnetization variation continuous in time and this continuous approximation makes the critical dynamics approximate, the ground state remains quickly accessible and the ground state energy value becomes surprisingly accurate.
After some discussion on the
formulation of the annealing dynamics, the success (in comparison with
Parisi's estimate) of this quantum annealing technique in numerically
estimating the ground state energy of Sherrington-Kirkpatrick spin
glass model has been discussed. The precise reason for  the benefit of
quantum annealing, over the classical annealing, has been identified
with this de Gennes-Suzuki-Kubo annealing dynamics has been pointed
out.
\end{abstract}

\maketitle

\section{Introduction}

Bardeen--Cooper--Schrieffer (BCS) theory \cite{Bardeen1957} of superconductivity, proposed in 1957, had been the first significant theory of cooperatively interacting many-body quantum condensed matter systems. It had been spectacularly successful in interpreting a wide range of laboratory observations of the static behavior of superconducting phase transition quantum condensed matter. In the following year, Anderson showed \cite{Anderson1958} that the BCS theory is, in effect, a mean-field theory of the Cooper pair of (cooperatively) interacting electrons (mapped to XY spins) near the Fermi surface in the presence of a transverse field of strength determined by the free-electron energy. The mean-field theory then effectively reduces the superconductivity transition to that of the static transition of a cooperatively interacting (classical) Ising system subjected to a (quantum) transverse field. For each pseudospin (corresponding to the wave vectors of the electrons near the Fermi surface), the strength of the mean field is then the square root of the sum of the squares of the free-electron energy and of the gap parameter (Cooper-pair energy), leading to the self-consistent BCS gap equation. Setting the gap to zero at the transition temperature then gives the celebrated BCS relation between the zero-temperature gap and the superconducting transition temperature. It may be mentioned here that the BCS theory of the superconducting phase transition of phonon-induced interacting quantum many-body systems had essentially been for a classical transition at a finite-temperature superconducting transition.

Very soon, the general nature of the phase transitions, including the quantum transitions at zero temperature, in Ising systems driven by such transverse or quantum fields was studied in connection with the structural phase transitions in KDP (potassium dihydrogen phosphate or $\mathrm{KH_2PO_4}$, widely used in nonlinear optics, electro-optics, and laser technology) type systems, starting in 1963 with de Gennes \cite{deGennes1963}. It was extended by Brout, Muller, and Thomas \cite{Brout1966} in 1966, viewing the structural transitions as mode-softening of the collective phonon modes coupled with the proton-tunneling modes in such long-range cooperatively interacting systems. This mean-field theory could be easily extended to the zero-temperature (quantum) transition, where the proton tunneling in hydrogen-bond double-well potentials at each lattice site gives rise to an electrical dipole, inducing a cooperative order-disorder ferroelectric transition and leading to extensive literature on quantum phase transitions starting in 1970 (see, e.g., Refs.~\cite{Pfeuty1970,Stinchcombe1973,Chakrabarti1996}). These studies on the phase transitions in the transverse-field Ising model had all been for the static behavior of the transitions (both classical and quantum).

Following them, the dynamical behavior of transverse-field Ising systems under externally driven fields received attention, including dynamic hysteresis in pure Ising magnets employing the Suzuki--Kubo mean-field dynamics \cite{Suzuki1968}. First, dynamic hysteresis in pure Ising magnets was investigated in mean-field Ising systems, both classical (see, e.g., Ref.~\cite{Acharyya1994}) and quantum \cite{Acharyya1994Quantum} systems (where the longitudinal field and the tunneling or transverse field varied periodically with time in the respective cases; see Refs.~\cite{ChakrabartiAcharya1999,Chakrabarti1996} for extensive reviews). Afterwards, this mean-field quantum dynamics for heat engines with a pure Ising system as the working fluid (with both longitudinal and transverse fields varying cyclically as the bath temperature changes from that of the heat source to that of the sink) was studied \cite{AcharyyaChakrabarti2024} to show that quantum heat-engine efficiencies can approach the Carnot value while the corresponding classical engine cannot. Though these theoretical modelling investigations gave several promising and encouraging results, there were not many comparisons with either experimental or accurate theoretical predictions.

\section{Quantum Annealing and Complex Many-Body System Ground-State Energy}

Since the exciting discovery and development of the simulated annealing technique in 1983 by Kirkpatrick, Gelatt, and Vecchi \cite{Kirkpatrick1983} (having a record of more than 65,000 citations already, according to Google Scholar) for optimization or finding the ground-state energy or cost function of frustrated classical many-body systems, people started exploring computationally (NP-)hard problems. Borrowing from metallurgy, where a material is cooled gradually from its hot molten state, the strategy is to lower an artificial (``simulated'') noise level slowly while minimizing the cost function. A standard example is the traveling-salesman problem (TSP), in which the shortest route through $N$ cities must be picked out of $N!/2$ candidate tours. To move from a poorer local minimum to a better one, the search relies on thermal jumps across the intervening cost barriers. When these barriers become very high (of order $N$, as in the $N$-city TSP), such jumps are so rare that classical annealing cannot deliver the optimal solution within any finite time. The problem became clearer in finding the ground-state search for the $N$-spin Ising spin-glass problem, say, in the model proposed by Sherrington and Kirkpatrick (SK) in 1975 \cite{Sherrington1975}. Here, however, the discovery of the celebrated ultrametricity conjecture by Parisi \cite{Parisi1979} helped an accurate estimate of the ground-state energy per spin \cite{Parisi1980}. It was difficult to find using classical simulated annealing. The route to quantum annealing began with the 1981 study of the Ising spin glass in a transverse field \cite{Chakrabarti1981}. It was followed in 1989 by the proposal that, in the SK model, quantum fluctuations can tunnel through barriers which are macroscopically high but narrow, and hence hard to cross by classical fluctuations \cite{Ray1989}. These developments culminated in the 1998 work of Kadowaki and Nishimori \cite{KadowakiNishimori1998}, which established the quantum annealing technique (reviewed in Ref.~\cite{DasChakrabarti2008}).

\begin{figure}[tbh]
\includegraphics[width=\columnwidth]{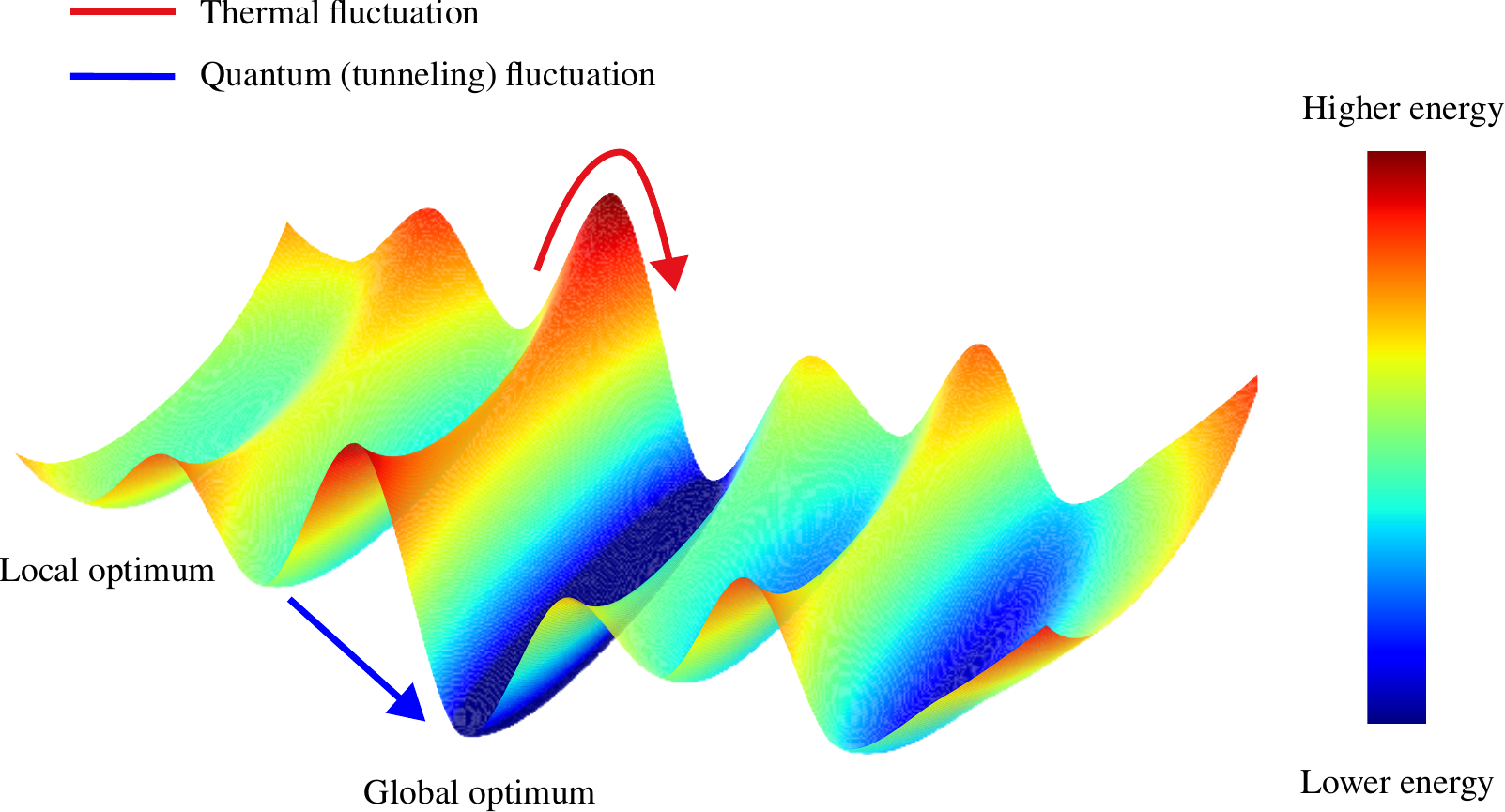}
\caption{Sketch of the two annealing routes across a rough cost-function (energy) surface. A thermal fluctuation (red arrow) must climb over a high barrier, with an escape probability that falls off exponentially with the barrier height only. A quantum fluctuation (blue arrow) instead tunnels from a local to the global optimum, with a probability that falls off exponentially in the barrier width times the square root of its height, so that the height dependence disappears for a very narrow barrier. Colors run from low (blue) to high (red) energy.}
\label{schematic}
\end{figure}

Figure~\ref{schematic} contrasts thermal (classical) and quantum annealing. The quantum protocol seeks the lowest value of a cost function, here the energy of the Ising spin glass. One begins deep in the quantum paramagnetic phase, in which every configuration carries the same weight, and gradually weakens the transverse (tunneling) field. For a sufficiently slow schedule the state of the system tracks the lowest-energy state of the Hamiltonian at each instant, so that once the field vanishes one expects to reach a ground state of the classical spin glass, i.e., a solution of the optimization task. The field term thus supplies the ``kinetic'' part, which fails to commute with the cost (potential) part and takes over the role that temperature has in simulated annealing. The two methods differ in how barriers are negotiated. Thermal activation over a barrier of height $\Delta$ has probability $\exp(-\Delta/T)$, set by the height alone. For tunneling through an isolated barrier of the same height, the probability is roughly $\exp(-w\sqrt{\Delta}/\Gamma)$, where the width $w$ also enters \cite{Ray1989,DasChakrabarti2008}. This extra control parameter helps greatly in landscapes where shallow local minima are enclosed by high, narrow walls, since tunneling can then release a system that thermal noise would leave trapped. In an $N$-spin glass with barriers of height of order $N$, the time required grows as $\exp(\sqrt{N})$ at fixed width, compared with $\exp(N)$ thermally, and may lose its dependence on $N$ altogether when the width shrinks as $1/\sqrt{N}$. Quantum annealing can therefore be superior to thermal annealing in such cases.

The de Gennes--Suzuki--Kubo mean-field Ising dynamics has been applied to the celebrated problem of quantum annealing \cite{DasBiswasChakrabarti2025,DasBiswasChakrabartiInPress}.

\section{De Gennes-Suzuki-Kubo mean field Ising annealing dynamics}
We consider an Ising spin glass subjected to a transverse field, described by

\begin{equation}
 H^{} = - \sum_{i < j} J_{ij}\sigma_i^z\sigma_j^z
 -\Gamma \sum_i \sigma_i^x,
\label{sk_h}
\end{equation}

\noindent Here $\sigma^{z,x}$ are Pauli matrices, and the quenched random couplings $J_{ij}$ fix whether the bond joining spins $i$ and $j$ is ferromagnetic or antiferromagnetic.

A simpler description follows from the mean-field approximation (see, for example, \cite{Chakrabarti1996,DasBiswasChakrabarti2025}), in which Eq.~[\ref{sk_h}] is replaced by an effective field $\vec{h}^{\text{eff}}$ acting on coarse-grained spins $\vec{m}^{[c]}(=\langle\vec{\sigma}^{[c]}\rangle)$. For a given disorder realization [c] of $J_{ij}$, the mean-field Hamiltonian is then

\begin{equation}
 H^{[c]}= - \sum_i  \vec{h}_i^{\text{eff}\,[c]}\cdot\vec{m_i}^{[c]}. 
\end{equation}

\begin{figure*}[tbh]
\includegraphics[width=14cm]{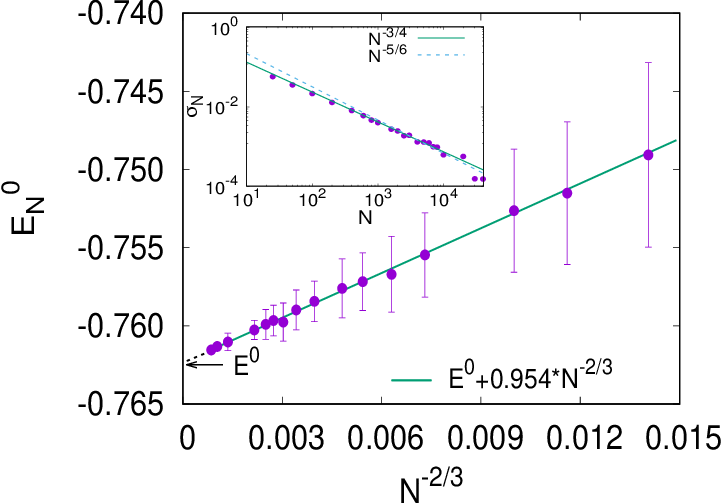}
\caption{SK model annealed from the quantum paramagnet down to the spin glass at zero transverse field. Main panel: energy at each system size versus $N^{-2/3}$, consistent with $E^{0}_{N}\sim N^{-2/3}$. A least-squares fit with the exponent fixed at 2/3 extrapolates to $E^0=-0.7623\pm 0.0009$ as $N \rightarrow {\infty}$, to be compared with Parisi's $E^0=-0.7631 \dots$; the quoted uncertainty allows for the largest error among the points from $N=20000$ upward. Inset: sample-to-sample fluctuation $\sigma_N$ of $E^0_N$. The law $\sigma_N \sim N^{-3/4}$ describes the full range well, while $\sigma_N \sim N^{-5/6}$ appears somewhat better at large $N$. Averages use $1000,800,500,300,100,100,80,50,50,50,50,20,24,8,8$ and $4$ disorder samples for $N=600,800,1000,1600,2000,2500,3000,4000,5000,6000,7000,8000,10000,20000,30000$, and $40000$, in that order. Taken from Ref.~\cite{DasBiswasChakrabartiInPress}.}
\label{en0}
\end{figure*}

The effective field $\vec{h}^{\text{eff}}$ has two components, one is Curie-Wiess type cooperative interaction among spins of the z-component corrected by the modified Thouless-Anderson-Palmer (TAP) reaction field $(1-q)m^z$ (see refs. \cite{DasBiswasChakrabarti2025,DasBiswasChakrabartiInPress} for the justification of modified TAP field)and the other is due to the external transverse field ($\Gamma$):

\begin{equation}
   {\vec{h}_i^{\text{eff}\,[c]}}= {{h}^{z\,\text{eff}\,[c]}_i}\hat{z}+{h_i}^{x\,\text{eff}\,[c]}\hat{x},
\end{equation}
\noindent where
%\begin{widetext}
\begin{equation}
\left|\vec{h}_i^{\text{eff}\,[c]}\right| = \left[ \left( \sum_j J_{ij} m_j^{z\,[c]} -\left(1 - q^{[c]}\right)\, m_i^{z\,[c]} \right)^2 + \Gamma^2 \right]^{1/2}  \tag{3a}
 %\vec{{{h'_i}^{eff}}^{[c]}} =\left[\left(\sum_j J_{ij} {{m_j}^z}^{[c]}+ (1 - {q^z}^{[c]}){{m_i}^z}^{[c]}}\right)^2 + h^2\right]^{1/2},   
\end{equation}
%\end{widetext}
\noindent with 
\begin{equation}
   h_i^{z\,\text{eff}\,[c]}= \sum_j J_{ij} m_j^{z\,[c]} - \left(1 - q^{[c]}\right)\, m_i^{z\,[c]} \tag{3b}
\end{equation}
\noindent and 
\begin{equation}
h_i^{x\,\text{eff}\,[c]} = \Gamma. \tag{3c}
\end{equation}

\noindent In this expression $\vec{m}_i^{[c]} = \langle\vec{\sigma}_i^{[c]}\rangle$, with $< \cdot >$ indicating a thermal average. The order parameter of the spin glass, $q (=[q^{[c]}]_{av})$, is obtained from
\begin{equation}
q = \frac{1}{N} \left[\sum_{i=1}^N \left(m_i^{z\,[c]}\right)^2\right]_{av} .
\end{equation}

Following Refs.~\cite{deGennes1963,Suzuki1968,Acharyya1994,Acharyya1994Quantum}, the time evolution of the Ising spins in the generalized de Gennes--Suzuki--Kubo mean-field scheme \cite{DasBiswasChakrabarti2025} obeys the coupled non-linear differential equations

\begin{equation}
 \frac{d\vec{m}_i^{[c]}}{dt} = - \vec{m}_i^{[c]} +
\tanh\left(\frac{|\vec{h}_i^{\text{eff}\,[c]}|}{T}\right) \frac{\vec{h}_i^{\text{eff}\,[c]}}{\left|\vec{h}_i^{\text{eff}\,[c]}\right|}.
\end{equation}
\noindent Written component by component, this gives separate evolution equations for $m^z$ and $m^x$:
\begin{equation}
\frac{d m_i^{x\,[c]}}{dt} = - m_i^{x\,[c]} +
\tanh\left( \frac{ \left| \vec{h}_i^{\text{eff}\,[c]} \right| }{T} \right) \cdot \frac{\Gamma} { \left| \vec{h}_i^{\text{eff}\,[c]} \right| } \tag{5a}
\end{equation}

and
\begin{equation}
\frac{d m_i^{z\,[c]}}{dt} = - m_i^{z\,[c]} +
\tanh\left( \frac{ \left| \vec{h}_i^{\text{eff}\,[c]} \right| }{T} \right) \cdot
\frac{ h_i^{z\,\text{eff}\,[c]}  }{ \left| \vec{h}_i^{\text{eff}\,[c]} \right| }
\tag{5b}
\end{equation}

Our interest is in purely quantum annealing, so we take $T = 0$ and vary only the transverse field, using the schedule $ \Gamma(t) = \Gamma(t=0)[1-t/\tau]$ with an initial value $\Gamma(t=0)=\Gamma_0\ge\Gamma_c$. For the SK model we use $\Gamma_c=1$ (the phase boundary is given in Ref.~\cite{Chakrabarti1996}). At zero temperature each `$\tanh$' factor in Eqs. (7a) and (7b) equals one. Although $t$ in (Eq. 7) denotes physical time, numerically it serves as a discrete iteration index, and the differential equations then reduce to the maps
\begin{equation}
m_i^{x\,[c]}(t+1) =
\frac{ \Gamma(t) }{ \left| \vec{h}_i^{\text{eff}\,[c]}(t) \right| }
\tag{5c}
\label{discrete_mx}
\end{equation}
and
\begin{equation}
m_i^{z\,[c]}(t+1) =
\frac{ h_i^{z\,\text{eff}\,[c]} (t) }{ \left| \vec{h}_i^{\text{eff}\,[c]} (t)\right| }.
\tag{5d}
\label{discrete_mz}
\end{equation}

For the Sherrington-Kirkpatrick (SK) model the $J_{ij}$ in Eq. (\ref{sk_h}) has got the distribution

\begin{equation}
P (J_{ij}) = (1/J)(N/2\pi)^{1/2}
\exp[-(N/2)(J_{ij}/J)^2],       
\end{equation}
\noindent with 
\begin{equation}
[J_{ij}^2]_{av} - [J_{ij}]_{av}^2
= J^2/N = 1/N.
\end{equation}

We apply the same dynamics to find the ground-state energy of the Edwards--Anderson (EA) model on a square lattice, whose Hamiltonian is
\begin{equation}
    H_{EA} = - \sum_{<ij>} J_{ij}\sigma_i^z\sigma_j^z-\Gamma \sum_i \sigma_i^x.
\end{equation}
In contrast to the SK case, the first sum now includes nearest-neighbor pairs only. The couplings $J_{ij}$ are mostly drawn from a bimodal distribution ($ \pm 1 $, equally likely); a Gaussian distribution of zero mean and unit variance is used in just one case. At $\Gamma=0$ there is no spin-glass transition at any finite $T$, but at $T=0$ a critical transverse field ($\Gamma_c$) separates the spin-glass and paramagnetic phases \cite{RiegerYoung1994}. To estimate the ground-state energy we again iterate Eqs. (\ref{discrete_mx}) and (\ref{discrete_mz}), now with $h_i^{z\,\text{eff}\,[c]}= \sum_{j\in n.n} J_{ij} m_j^{z\,[c]}- \left(1 - q^{[c]}\right)\, m_i^{z\,[c]}$ and $h_i^{x\,\text{eff}\,[c]} = \Gamma$, and with $q$ determined self-consistently as the annealing proceeds. The mean-field treatment is thus the one used for the SK model, except that the cooperative term involves only four neighbors. Its use here has no a priori justification; the resulting energies in the thermodynamic limit, discussed in the next section, provide the test \textit{a posteriori}.

\section{Discussion: Quantum Advantage}

In this mini-review, we have followed the line of development that starts with the mean-field theories of BCS and Anderson, through the transverse-field Ising model of de Gennes and of Brout, Muller and Thomas, and incorporates the Suzuki--Kubo dynamics for the Ising systems, to arrive at the quantum annealing dynamical equations for frustrated many-body systems. The de Gennes--Suzuki--Kubo mean-field dynamics, for situations under the transverse field reduction $\Gamma(t)=\Gamma_0[1-t/\tau]$ at $T=0$, served to estimate ground-state energies for two very dissimilar spin glasses: the SK model, with infinite-range couplings, and the EA model on a square lattice, with short-range ones. Here we recall the main features of these studies and discuss why the dynamics works efficiently.

For the SK model, the energy per spin obtained at the end of the annealing (i.e., when the transverse field has been reduced to zero), for a given system size, approaches the $N\to\infty$ value as $N^{-2/3}$ (Fig.~\ref{en0}). The extrapolated value, $E^0=-0.7623\pm 0.0009$, is very close to the Parisi value $-0.7631\ldots$ \cite{Parisi1980}, which is obtained from the ultrametric (replica symmetry broken) solution \cite{Parisi1979}. As mentioned in the Introduction, this ground-state energy is difficult to find using classical simulated annealing. It is also worth noting that the sample-to-sample fluctuations $\sigma_N$ of the energy decrease with $N$ as a power law, so that the largest sizes need fewer disorder realizations, which is what makes the estimates for the very large systems (up to $N=40000$) meaningful even with a small number of realizations.

Let us now come to the reason why this annealing could be carried out up to such large system sizes. As discussed in the Introduction (see Fig.~\ref{schematic}), the thermal annealing has to cross barriers of height of order $N$ through jump-like fluctuations, with probability of order $\exp(-N/T)$, and the quantum annealing in the true quantum mechanical sense has to tunnel through them. In the mean-field dynamics considered here, none of these is required. At $T=0$, as the transverse field is applied, the $x$-component of the magnetization of each spin is determined (Eq.~(\ref{discrete_mx})) by

\begin{equation}
\label{mx_eff}
m_i^{x\,[c]} = \frac{\Gamma}{\left|\vec{h}_i^{\text{eff}\,[c]}\right|} = \frac{\Gamma}{\left[\left(h_i^{z\,\text{eff}\,[c]}\right)^2+\Gamma^2\right]^{1/2}},
\end{equation}

\noindent so that, for $\Gamma$ small compared to the cooperative field, $m^x$ is affected linearly in $\Gamma$. The cooperative sum over the $N$ spins in $h^{z\,\text{eff}}$ has just a $1/N$ order contribution in the prefactor. The $z$-component is affected as well (due to tunnelling effect) because of the constraint (at $T=0$)

\begin{equation}
(m_i^{x})^2+(m_i^{z})^2=1,
\label{constraint}
\end{equation}

\noindent following Eqs.~(\ref{discrete_mx}) and (\ref{discrete_mz}). Any change in $m^x$ (directly through the tunneling field $\Gamma$) will be accompanied by the corresponding change in $m^z$ following Eq.~(\ref{constraint}). The variations in the cooperative interaction term (for $h^z$) sees at most a $1/N$ order prefactor (unlike the $e^{-N}$ term in thermal annealing). 
Both the components thus respond smoothly (algebraically) to a change in $\Gamma$. There is no $\exp(-N)$ type slowing down of the computed internal magnetization ($m^z$), of the kind that the thermal barrier crossing would require, in quantum annealing. The effect of the transverse field is to continuously deform the spin vectors, and not to wait for rare jumps over barriers of height of order $N$. Put differently, the transverse field smoothens the cost-function landscape at large $\Gamma$ and the system follows the evolving minimum as $\Gamma$ is reduced. This is the reason why the annealing is faster in this case, and we could reach the largest system size. Further, the cost of each iteration is only that of the evaluation of the effective fields, i.e., a sum over $N$ terms for each spin for the SK model and over four terms for the EA model on square lattice.

The same dynamics was employed for the EA model on the square lattice, with the Hamiltonian $H_{EA}$ having the nearest-neighbor interaction only. In two dimensions, and unlike its infinite-range counterpart, this model orders as a glass at no finite temperature when $\Gamma=0$; at $T=0$, however, tuning the field through $\Gamma_c$ takes it between the glassy and paramagnetic phases. Most runs used $\pm 1$ couplings of equal weight, and one used Gaussian couplings (mean zero, variance one). Here the cooperative part of the effective field, $h_i^{z\,\text{eff}\,[c]}=\sum_{j\in n.n}J_{ij}m_j^{z\,[c]}-(1-q^{[c]})m_i^{z\,[c]}$, runs over the four nearest neighbors only, while the transverse part, $h_i^{x\,\text{eff}\,[c]}=\Gamma$, remains unchanged, and $q$ is computed self-consistently during the annealing. The argument given above for the SK model about the absence of $\exp(-N)$ type barrier crossing in the dynamics applies equally here, since the update rules of Eqs.~(\ref{discrete_mx}) and (\ref{discrete_mz}) are of the same form. Because of the short range of the interaction, the cost of an iteration is also of order $N$ only, which allows one to go to large lattices and to estimate the ground-state energy in the thermodynamic limit.

It should be mentioned that the use of the mean-field dynamics for the EA model cannot be justified \textit{pre facto}. The effective field acting on a spin in a short-range model is not self-averaging as in the infinite-range models, and the correlations among the neighboring spins, which are ignored in the mean-field treatment, are not small. The justification is therefore \textit{post facto}: it rests on the quality of the ground-state energy estimates obtained in the thermodynamic limit numerically using the quantum annealing technique (Eqs.~(\ref{discrete_mx}) and (\ref{discrete_mz})), when compared with the accurate estimates available. We also note that the dynamics studied here is a deterministic, classical-vector one. It does not contain any quantum coherence or entanglement, and the fast annealing seen here should not be taken as a statement about any quantum speedup. What it shows is that the transverse field, introduced following the ideas of quantum annealing and treated at the level of the de Gennes--Suzuki--Kubo mean field, provides an efficient heuristic for estimating the ground-state energy of complex many-body systems. Finally, the number of disorder realizations for the largest sizes is rather small (compared to those for the SK model; see Fig.~\ref{en0}), and the exponents of the finite-size scaling (e.g., for $\sigma_N$) can change somewhat with more averaging and larger system sizes.

The same approach may be applied to other frustrated or disordered systems, among them the NP-hard optimization tasks noted in the Introduction; the TSP, for instance, has an equivalent Ising spin-glass formulation. Other annealing schedules for $\Gamma(t)$ and finite temperatures can also be considered within the same dynamics. A comparison with the results from the quantum Monte Carlo or exact solutions on small systems, and with the performance of the classical simulated annealing, will be of interest.

To summarize, we have traced the route from Anderson's pseudospin formulation of the BCS theory, through de Gennes' transverse-field Ising model, to quantum annealing in complex many-body systems. With the Suzuki--Kubo mean-field dynamics, extended to include the transverse field, the ground-state energy can be estimated numerically for large systems. In particular, the continuous mean-field approximation (Eqs.~(\ref{discrete_mx}) and (\ref{discrete_mz})) makes (as indicated in Fig.~\ref{schematic}) the escape probability independent of the barrier height in the limit of very narrow barriers. The same approximation limits the accuracy with which the critical point and the critical dynamics are described, but the ground-state is quickly accessibly and the ground state energy is surprisingly accurate. The advantage over classical annealing lies in the way the transverse field lets the system evolve: as seen from Eq.~(\ref{mx_eff}), the cooperative sum over $N$ spins affects (even for the longitudinal spin component through the constraint (\ref{constraint}) at $T=0$) only the prefactor, of order $1/N$, and no activated jumps over barriers of height of order $N$ are required. Figure~\ref{en0} illustrates this advantage, with simulations of the SK model reaching sizes up to $N=40000$ and an extrapolated energy close to the Parisi value. It also indicates that the same dynamics may offer a simpler route to the ground-state search in the EA model.

\begin{acknowledgments}
We are grateful to Soumyaditya Das for collaboration at the earlier stages of the development of this technique and to Sudip Sarkar for helping with Fig.~\ref{schematic}. 
\end{acknowledgments}

\end{document}